# Every Watt Counts: Tracing Power Conversion Efficiency Losses from “Grid to GPU” Under Fluctuating AI Training/Inference Loads

*Heetarth Joshi*, Fang Chen Lin*, Ali Alenezi*, Prasad Enjeti***
**Student member IEEE, **Fellow IEEE*
Department of Electrical & Computer Engineering, Texas A&M University, College Station, TX – 77843, USA, Email: enjeti@tamu.edu

*Abstract:* AI training and inference workloads introduce repetitive load fluctuations, typically swinging from 1 pu to 0.2 pu at approximately 0.1Hz to 3Hz, that propagate through the cascaded power conversion stages of data centers, affecting their conversion efficiency. This paper presents an analytical and experimental investigation of power conversion efficiency under fluctuating AI loads. An energy-based cycle average methodology is proposed to estimate conversion efficiency under square wave loading. Experimental investigations are performed on a laboratory scale 3kW AI rack using representative AI load profiles and controlled square wave loads with varying duty ratios, current excursions and fluctuation frequencies. The analysis is further extended to the 1V processor supply using independently reported point of load converter efficiency characteristics.

## I. INTRODUCTION

The rapid growth of generative AI has significantly increased the electrical power requirements of modern data centers. Large-scale AI training systems employ thousands of graphics processing units (GPUs) operating concurrently, resulting in power levels substantially higher than those associated with conventional computing infrastructure. These large AI training clusters repeatedly alternate between compute intensive and communication or synchronization phases, creating sustained power swings [1] that are not just confined to the rack, but they propagate through every stage of the cascaded power conversion chain, front end AC-DC power factor correction (PFC) stage, DC bus and the point of load conversion, thus elevating the RMS and peak currents, ripple and subjecting the components to increased stress [2]. Current AI racks such as the NVIDIA GB200 NVL72 are specified at approximately 132kW per rack and projected to increase to 1MW [3]. Fig. 1 summarizes the major Grid to Chip architectures that are widely used [4]. These architectures can involve multiple power conversion stages between the utility and chip power delivery, which can be affected by such load fluctuations at the chip level, decreasing the overall efficiency of the entire system [5] [6]. These dynamics were measured directly [7], showing that large scale training spanning tens of thousands of GPUs produce tens of megawatts of oscillations in the 0.1 to 3Hz band.

The published efficiency figures are almost universally specified at static load points. A critical open question and the focus of this paper is how each architecture and each conversion stage performs under the low frequency fluctuating load profiles characteristic of AI training and inference, where time varying operating points, elevated ripple currents, and repetitive thermal cycling can materially degrade both efficiency and component lifetime [8]. Fig. 1(a) shows the conventional architecture which takes in AC power into the rack converter is on the rack to the 1V chip level power. This is being replaced by the architectures 1(b) and 1(c) where the AC-DC power conversion is done in a side car, outside of the rack facility and an 800 V DC power is supplied to the rack. This 800 V is then converted to the next usable voltage levels in the rack. This is expected to be replaced by a Solid-State Transformer (SST) based conversion for the generation of 800 V DC input. The conversion stages are validated and analyzed on a laboratory scaled 3 kW AI rack constructed from commercially available conversion stages feeding a programmable electronic load on 48 V DC bus.

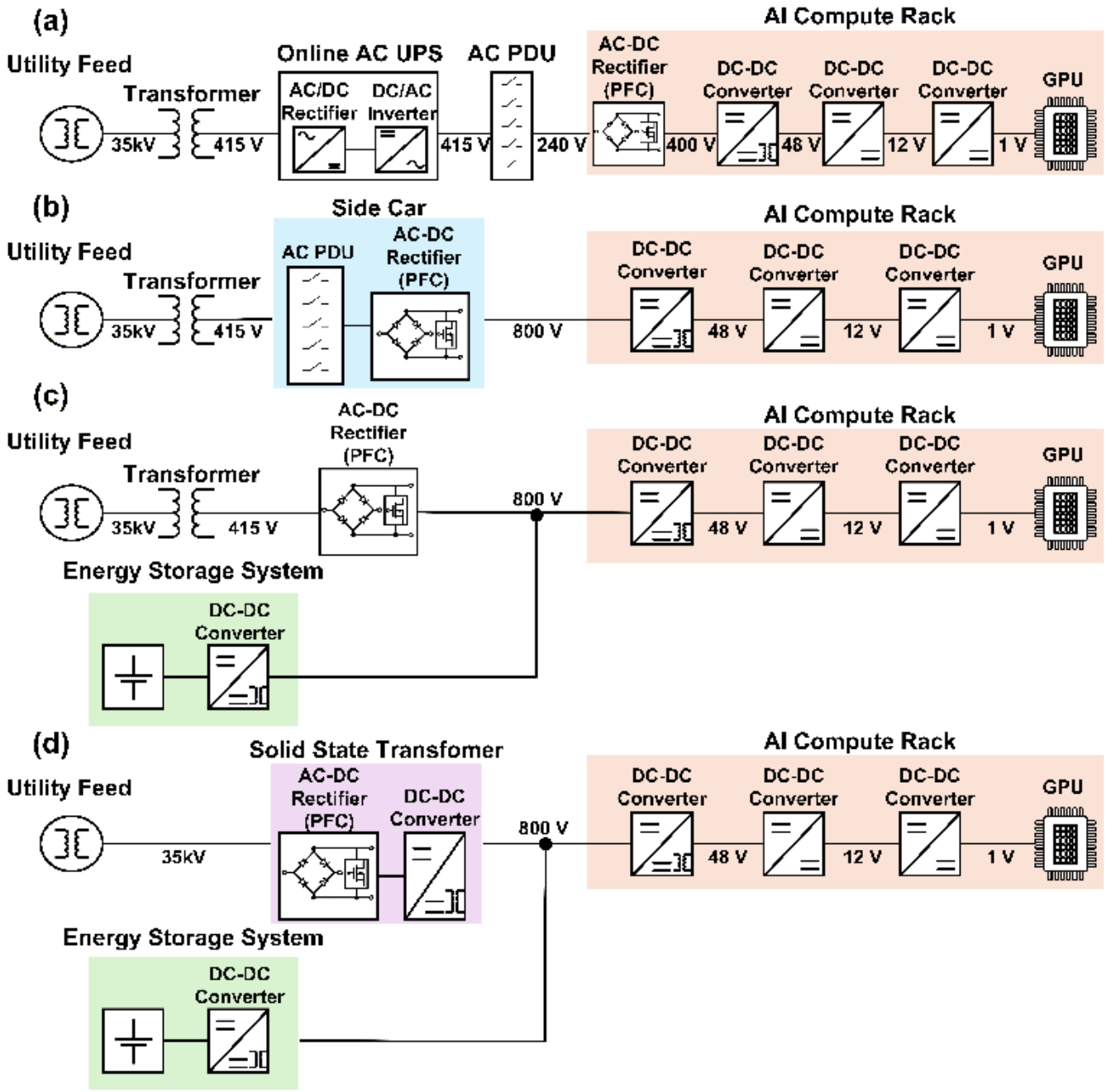

*Fig 1 Comparison of power-delivery architectures for high-power AI compute racks: (a) conventional AC distribution with rack-level PFC and isolated 48 V conversion, (b) sidecar AC-to-DC conversion with an 800 V DC distribution bus, (c) centralized 800 V DC distribution, and (d) solid-state-transformer-based conversion.*

## II. ANALYSIS OF POWER CONVERSION LOSSES UNDER FLUCTUATING LOAD

This paper analyzes the architecture 1 discussed in Fig. 1(a), which consists of all the power conversion stages on the rack level, from AC input supply to the 1V chip level output. The considered system can be seen in Fig. 2.

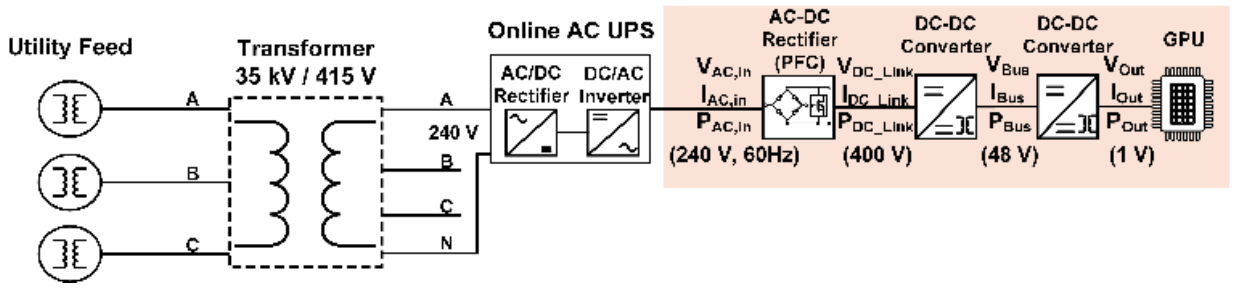

*Fig 2 Grid to Chip data center architecture*

## *A. AI Load Profile Characterization*

Unlike conventional steady state loads, the power demands of an AI load varies throughout the execution of training or inference workloads. Periods of high computational activity are interspersed with communication, synchronization, and other operations having different power requirements. Consequently, the resulting power demand contains repetitive transitions between relatively high and low power operating conditions.

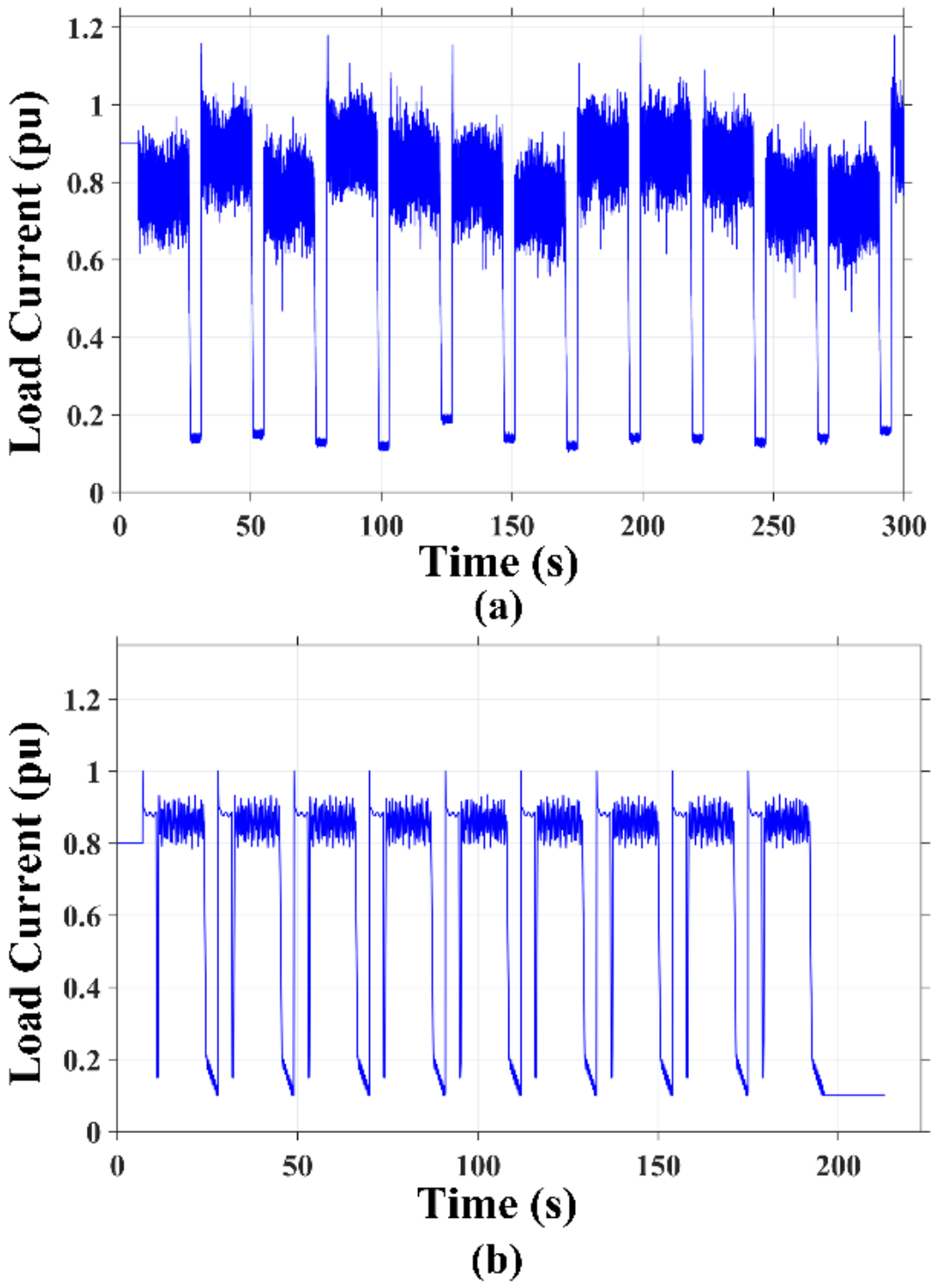

*Fig, 3 AI load profiles (a) Generalized AI training load profile [9], (b) DGX-H100 Rack AI training load profile [7]. Note the low frequency nature of the load variation.*

Fig. 3 shows typical AI load profiles reported in [9] [7]. Although the exact waveform depends on the workload and computing architecture, the profiles demonstrate several characteristics relevant to the power conversion system, including changes in the load magnitude, unequal durations at different operating levels, and repetitive load transitions.

Since several load characteristics vary simultaneously within an AI workload, the influence of individual parameters on power conversion efficiency cannot be readily isolated. Therefore, the general high and low load behavior of the AI workload is represented using a simplified two level square load. This representative enable a systematic investigation of the influence of load current excursion, duty ratio, and fluctuation frequency on power conversion efficiency.

## *B. Energy-based cycle average methodology*

The power conversion efficiency of a power converter is dependent on its operating point. As shown by the measured static efficiency characteristics of the AC-DC and DC-DC stages, the conversion efficiency varies with output load current. Therefore, when the rack load fluctuates, the converter do not operate continuously at the efficiency corresponding to the average load. Instead, their operating points repeatedly move along the efficiency curve between the instantaneous load levels

An energy based cycled average methodology is proposed for the AI load profiles shown in Fig. 3a and Fig. 3b, a simplified two level square wave load is derived as shown in Fig. 4. The output current over one complete load period can be expressed as:

$$I_o(t) = \begin{cases} I_H, & 0 \le t < DT \\ I_L, & DT \le t < T \end{cases} \tag{1}$$

Where $I_L$ and $I_H$ are the low and high current operating points, respectively, D is the duty ratio of the current interval, and T is the load fluctuation period. The Fig. 4 shows a square wave load at 50% duty cycle at an average current of 1584 A. The average output current is therefore

$$I_{avg} = DI_H + (1 - D)I_L \tag{2}$$

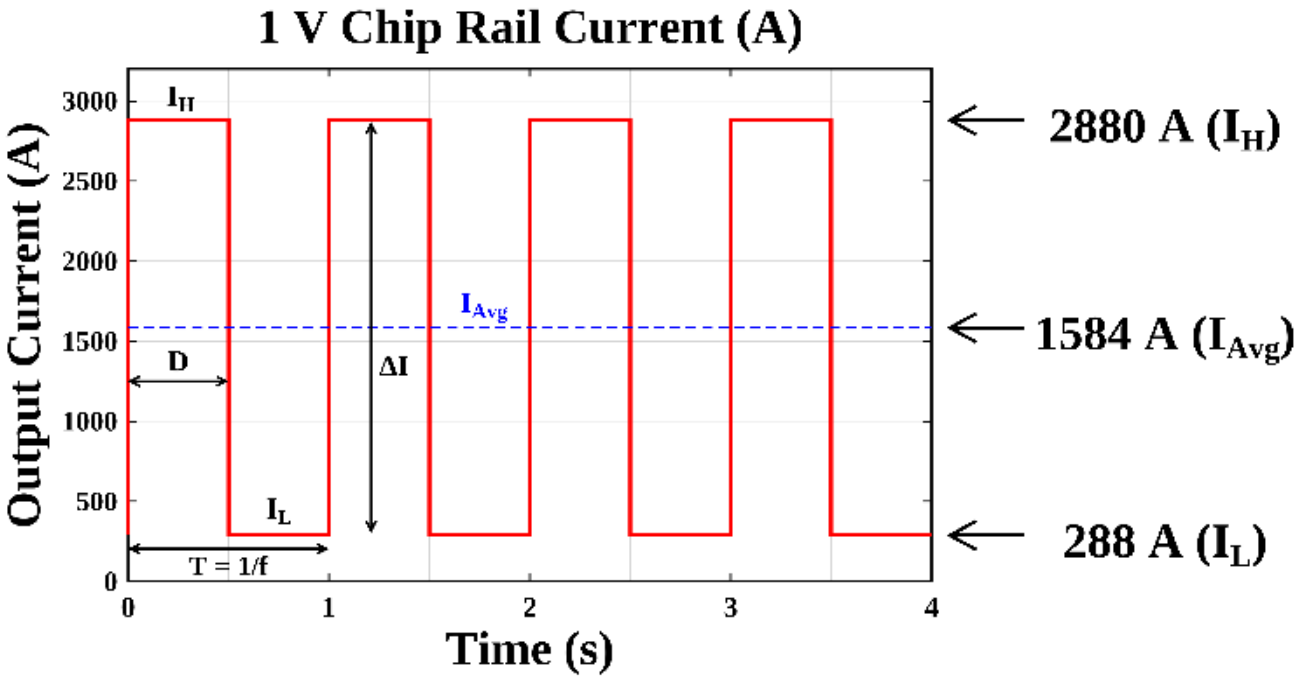

*Fig 4 Simplified AI Load Profile at 50% duty at 1V output bus. Note the low frequency nature of the load variation*

The load current excursion can be defined as

$$\Delta I = I_H - I_L \tag{3}$$

Multiple combinations of $I_H$, $I_L$ and D can produce the same average load current while forcing the converter to operate over significantly different regions of its efficiency characteristic.

For a converter having efficiencies $\eta_H$ and $\eta_L$ at two operating points, experiencing low frequency load variations, the effective conversion efficiency over one complete load period can be calculated by the energy based cycle average method as in eqn. 4.

$$\eta_{square\ wave} = \frac{DP_{o,H} + (1 - D)P_{o,L}}{DP_{i,H} + (1 - D)P_{i,L}} \tag{4}$$

Where $P_o$ is the output power and $P_i$ is the input power of the converter. Additionally, the input power can be estimated by utilizing the efficiency at the operating point as,

$$P_i = \frac{P_o}{\eta} \tag{5}$$

The formulation presented in eqn. 4 is termed as energy based cycle average methodology, this accounts for the efficiency variation caused by the converter operating at different steady state load points at a low frequency. It provides a quasi-static prediction of the conversion efficiency under fluctuating load conditions without explicitly considering additional losses associated with transient converter behavior.

### *C. Analytical Efficiency Evaluation of Cascaded Power Conversion Stages*

To analytically evaluate the influence of low frequency load fluctuations on the overall power conversion efficiency, the efficiency characteristics of the individual conversion stages are obtained experimentally for the PFC and LLC converters and independently reported experimental results [10]. Fig. 5 shows the overall grid to chip efficiency curve from 240 V AC input through to the 1 V chip output.

All efficiency characteristics are expressed as a function of the corresponding converter output power. Alternatively, when complete efficiency characteristics are unavailable, a simplified Vorperian based model can be employed to estimate the DC-DC converter efficiency over its operating range [11].

The PFC and the LLC converter efficiencies were captured experimentally and the 48 V to 1 V converter efficiency curve was obtained from the independently reported results. All the stages were then combined in order to calculate the overall efficiency of the system according to eqn. 6.

$$\eta_{overall,x} = \eta_{AC-DC,x} \times \eta_{DC-DC,x} \times \eta_{POL,x} \tag{6}$$

Where x represents the operating point of the power conversion system.

The operating point of each upstream converter is determined by the input power required by the corresponding downstream conversion stage, accounting for the conversion losses introduced at each stage.

For analytical investigation, a square wave load as shown in Fig. 4, fluctuating between 2.88kW and 288 W at the 1 V processor supply is considered. According to the eqn. 2 , the average output power at 1 V bus is 1584 W. The corresponding power and efficiency values at the high load, low load and equivalent constant average load operating points are summarized in Table I and Table II.

The efficiency of the cascaded power conversion system under square wave load condition can be calculated by substituting eqn. 5 into eqn. 4, resulting in,

$$\eta_{square\ wave} = \frac{DP_{o,H} + (1 - D)P_{o,L}}{D\dfrac{P_{o,H}}{\eta_H} + (1 - D)\dfrac{P_{o,L}}{\eta_L}} \tag{7}$$

*Table I Power levels of each node at High, Low and Average output power level*

| $P_{chip}$ (W) | $P_{Bus}$ (W) | $P_{AC}$ (W) |
| --- | --- | --- |
| 2880 ($P_H$) | 3063.39 | 3563.86 |
| 288 ($P_L$) | 323.19 | 427.74 |
| 1584 | 1679.42 | 1916.64 |

Using the corresponding power and efficiency values summarized in Table 1 and 2, the overall conversion efficiency under the fluctuating load condition is obtained as 79.37 %. For comparison, the overall conversion efficiency at the equivalent constant average load of 1584 W is 82.64%.

*Table II Efficiency of each converter at High, Low and Average output power level*

| $P_{chip}$ (W) | $\eta_{POL}$ (%) | $\eta_{PFC+LLC}$ (%) | $\eta_{sys}$ (%) |
| --- | --- | --- | --- |
| 2880 ($P_H$) | 94.01 | 85.96 | 80.81 ($\eta_H$) |
| 288 ($P_L$) | 89.11 | 75.56 | 67.33 ($\eta_L$) |
| 1584 ($P_{Avg}$) | 94.32 | 87.62 | 82.64 ($\eta_{Avg}$) |

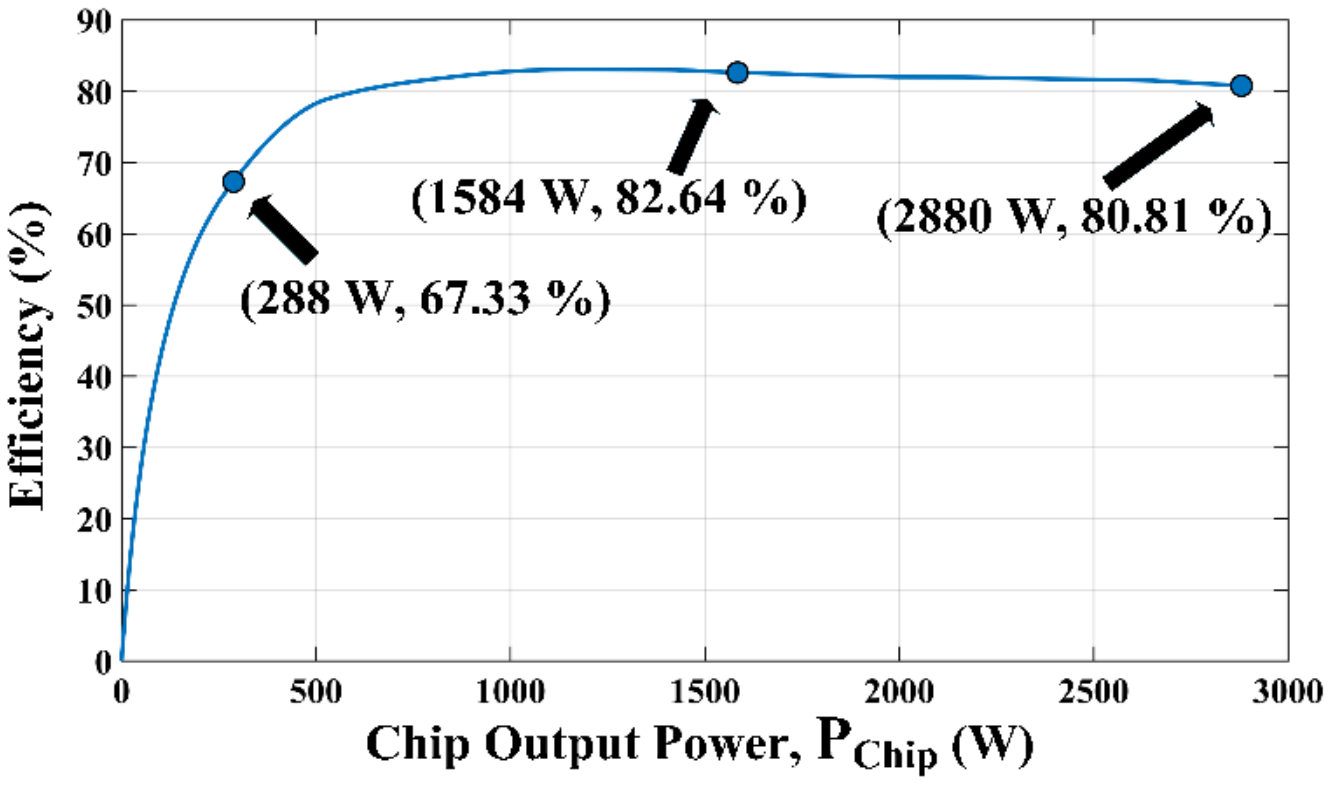

*Fig 5 Efficiency Curve for Grid to Chip conversion system from 240 V AC input to 1 V chip level output*

Although both operating conditions deliver the same average output power, the fluctuating load results in an efficiency reduction of approximately 3.27 percentage points, corresponding to a relative reduction of 3.97 %.

The analytical results demonstrate that the conversion efficiency under low frequency fluctuating load conditions is lower than the efficiency corresponding to the equivalent constant average load, even without considering additional transient losses. This reduction is attributed to the nonlinear efficiency characteristics of the individual conversion stages and the repeated movement between different load operating points. Applying the same methodology to the experimentally characterized converters enable the efficiency variation associated with operating point changes to be distinguished from additional effect associated with the dynamic response of the converters.

Additionally, the Vorperian approach of estimating the DC-DC converter efficiency [11] can be extended into estimating the converter losses of such a low frequency fluctuating profile. The required values for this calculation are the no load measure input power, full load measured input and output power. The efficiency of the square wave can be calculated with the same energy based average method as,

$$\eta_{square_wave} = \frac{P_{o,avg}}{\left\{D \times \left[(P_{o,A}) + (P_{oh}) + \dfrac{P_{o,A}^2}{P_{sc}}\right]\right\} + \left\{(1-D) \times \left[(P_{o,B}) + (P_{oh}) + \dfrac{P_{o,B}^2}{P_{sc}}\right]\right\}} \tag{8}$$

Where, $P_{sc}$ and $P_{oh}$ are derived according to the Vorperian efficiency formula and, D, $P_{o,A}$, $P_{o,B}$ and $P_{o,avg}$ are the duty cycle of the square wave fluctuation, output power at high load level, output power at low load level and the average output power respectively.

### *D. Variable Frequency of the load*

In addition to variations in load magnitude and duty ratio, AI training and inference workloads can exhibit repetitive low frequency power oscillations. Large scale AI workloads have been reported to produce low frequency power fluctuations predominantly in range of approximately 0.1 - 3Hz [7] [12], resulting from repeated transitions between compute intensive and synchronization phases. There variations cause the operating point of each power conversion stage to repeatedly transition between high load and low load conditions.

For these fluctuations, the average load current does not change but it changes the duration for which the converter remains at each operating point and the number of transitions between the two operating points per unit time. At lower fluctuation frequencies, the converter remains at each load level for a longer duration, allowing its electrical and control variables to remain closer to corresponding steady state operating condition. As the load fluctuation frequency increases, the dwell time at each operating point decreases and the converter is subjected to more frequent transitions between the high load and low load conditions.

Additionally, the voltage ripple and the RMS current on the DC Link and the output bus increases with an increase in the load frequency, which increases the stress on each components along with requirement for a bigger size of the component for a higher frequency load operation.

## III. EXPERIMENTAL SETUP AND AI LOAD CHARACTERIZATION

### *A. Experimental Setup*

The experimental platform used to evaluate the power conversion efficiency under fluctuating AI loads is shown in Fig. 2. Fig. 6 shows the laboratory scale system, the rack level power conversion path from the AC supply to the low voltage DC distribution bus. It consists of a programmable AC source, an AC-DC PFC rectifier, an isolated DC-DC converter and a programmable DC electronic load. The overall experimental power level is approximately 3 kW.

The programmable AC source supplies a 240 V rms input to the PFC rectifier. The PFC stage establishes a regulated 400 V DC link, which is subsequently converted by the isolated DC-DC converter to the approximately 48 V rack level DC bus (Fig. 2). A programmable electronic load connected to the 48 V output is used to reproduce constant and time varying load current profiles representative of AI training and inference workloads. This configuration allows the downstream AI load behavior to be imposed in a controlled manner while simultaneously observing its propagation thorough the upstream power conversion stages.

Voltage and current are measured at three locations along the conversion chain, the AC input, the 400 V DC Link and the output bus. The corresponding average powers are denoted as $P_{AC_in}$ , $P_{DC_Link}$ and $P_{out}$ respectively (see Fig. 2).

The experimental setup enables the influence of the same fluctuating load profiles to be evaluated independently at the PFC, isolated DC-DC, and the overall conversion levels. For fluctuating load conditions, the average power at each measurement location is obtained from the instantaneous voltage and current measurements over complete load cycles. The conversion efficiency is subsequently calculated using the ratio of the corresponding average output and input powers.

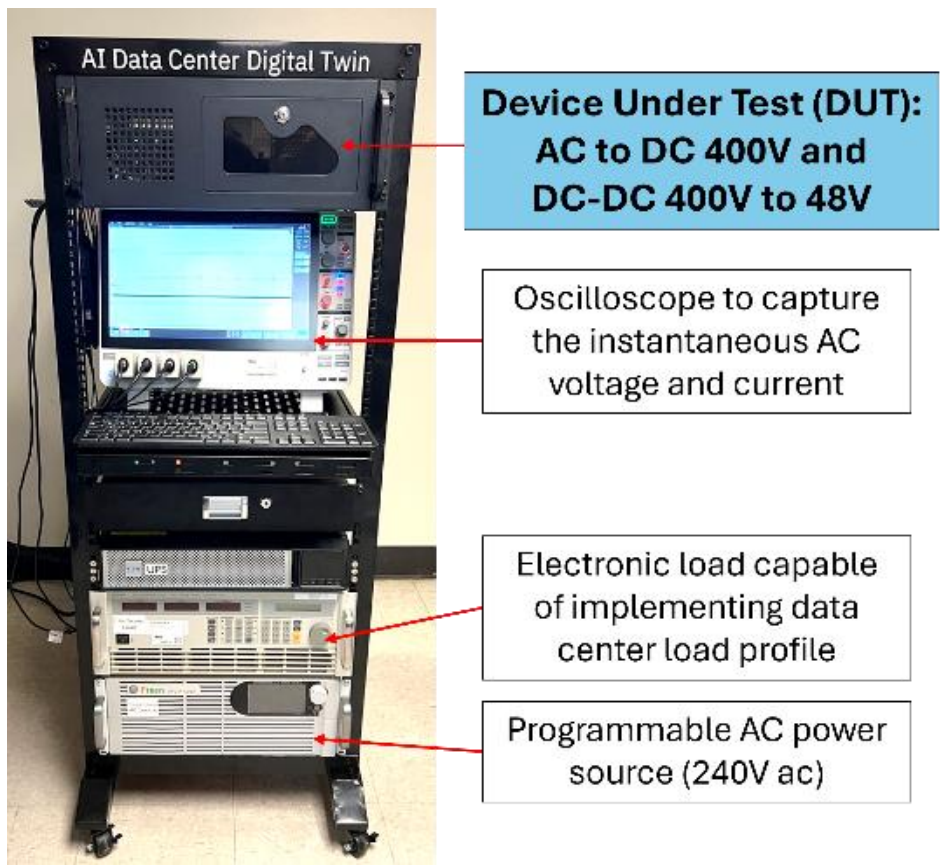

*Fig 6 Experimental 3kW laboratory setup – AI Data Center Digital Twin*

To maintain a consistent thermal condition during the fluctuating load measurements, the converter is initially operated continuously at the high load operating point until thermal steady state is reached. After this preconditioning period, the commanded load is changed to the corresponding fluctuating profile by alternating between the selected high and low load operating points at the specified duty ratio or fluctuation frequency. Consequently, the low load intervals are introduced while the converter remains thermally conditioned by the representative high load operation, rather than after allowing the converter to reach a separate low load thermal steady state. This procedure is used for all controlled fluctuating load measurement to reduce temperature variation as an independent factor when comparing the different load profiles.

### *B. AI Load Profile*

The representative AI load profile shown in Fig. 3(b) is reproduced using the programmable electronic load connected to the 48 V output bus. The normalized load profile is scaled according to the operating power range of the experimental platform while retaining its characteristic load fluctuations. The average output current of the AI load profile is set at 25 A.

For comparison, a constant current load corresponding to the reproduced AI load profile is also applied. This enables the conversion efficiency of the representative AI workload to be compared with the efficiency obtained under an equivalent average load condition.

The reproduced AI load profile provides an experimental evaluation of the combined influence of different load characteristics on power conversion efficiency. To further investigate the contribution of individual load characteristics, controlled experiments are performed using the simplified square wave load representation introduced in Section II-B

### *C. Controlled Characterization of AI load Fluctuations*

Based on the simplified square wave representation introduced in Section II-B, Fig. 4, a controlled two level load profiles are applied to the experimental platform to investigate the influence of load current excursion, duty ratio, and fluctuation frequency on power conversion efficiency at the 48 V output bus.

For each fluctuating load experiment, a corresponding constant current case is evaluated at the same average current. The constant current condition establishes the baseline performance of the power conversion system without load fluctuations. The corresponding average current is calculated using Eqn. 2.

The first controlled study investigates the effect of the load current distribution between the high and low current operating points. The fluctuation frequency is maintained constant at 1 Hz while the duty ratio is varied. For each duty ratio, $I_H$ and $I_L$ are selected such that approximately the same average load current is maintained. Consequently, the average output demand remains approximately unchanged, while the converter operates over different regions of its efficiency characteristic and for different durations at the high low load operating points.

The duty ratio is varied from 10 % to 90%, while maintaining an average load current of approximately 25 A. The corresponding load current excursion for each operating condition is calculated using Eqn. 3. This provides a controlled means of evaluating the combined influence of duty ratio and operating point excursion independently of a change in average load demand.

The second controlled study investigates the influence of the repetition frequency of the load fluctuation. For this study, $I_H$, $I_L$, and D are maintained constant while only the load fluctuation frequency is varied. The average current and the current excursion therefore remain unchanged between the different frequency cases.

The load fluctuation is varied from 0.1 Hz to 2 Hz at a fixed duty ratio of 50 %. 50 % duty cycle is selected as this case creates the maximum load current excursion on the power converter. Changing the load frequency modifies the duration for which the converters remain at each operating point, as well as the number of transitions between $I_H$ and $I_L$ per unit time.

The measured efficiencies for the controlled square wave loads are compared with the analytical predictions obtained using the methodology developed in Section II-C. For this comparison, the analytical predictions are evaluated at the corresponding experimental operating points using the static efficiency characteristics of the converters under comparable thermal conditions. This comparison enables the efficiency variation associated with movement along the static efficiency characteristics to be distinguished from additional effects associated with the dynamic response of the converters.

### *D. Extension to the 48 V to 1 V Point of Load Stage*

The experimental platform described in Section III-A directly evaluates the power conversion chain from the 240 V AC input to the 48 V rack level Dc bus. To extend the analysis toward the processor supply, the independently reported experimental efficiency characteristics of the 48 V to 1 V POL converter introduced in Section II-C are additionally considered [10].

The POL operating points are selected such that the corresponding input power requirements are consistent with the output power of the experimental characterized upstream conversion stages. The cycle energy average efficiency of the POL stage under fluctuating load conditions is estimated using the analytical methodology described in Section II-C.

The estimated POL efficiency is subsequently combined with the experimentally measured efficiencies of the upstream AC-DC and isolated DC-DC conversion stages to evaluate the cumulative conversion efficiency up to the 1 V processor supply.

Since the POL characteristics are obtained from an independent experimental study, the resulting grid to chip efficiency represents a combined analytical and experimental evaluation rather than a direct end to end experimental measurement.

## IV. EXPERIMENTAL RESULTS

### *A. Representative AI Load Profile*

The representative AI load profile introduced in Section II-A, Fig. 3(b) was reproduced using the programmable electronic load at the 48 V output bus. The profile has an average output current of approximately 25 A. For comparison, the power conversion system is also operated at a constant output current of 25 A, corresponding to approximately the same average load demand.

Fig. 7 shows the measured voltage and current waveforms at the AC input and rack level output bus while Fig. 8 shows the 400 V DC link measured waveforms the under the representative AI load profile. The load fluctuations imposed at the output bus propagate through the isolated DC-DC converter to the DC link and subsequently appear as variations in the envelope of the AC input current.

Table III summarizes the measured electrical parameters and conversion efficiencies for the two load conditions. Although the average output currents are approximately identical, the RMS output current increases from 24.89 A to 26.25 A under fluctuating AI load. A corresponding increase in RMS current is observed at the DC link and AC input. Additionally, the input power factor decreases from 0.993 to 0.947.

*Table III Comparison between Constant load at 25A and AI Load Profile with average load of 25 A*

| | Constant Load | AI Load Profile |
| --- | --- | --- |
| $I_{bus,avg}$ (A) | 24.89 | 24.96 |
| $I_{bus,rms}$ (A) | 24.89 | 26.25 |
| $I_{AC,rms}$ (A) | 5.52 | 5.86 |
| Power Factor | 0.993 | 0.947 |
| $P_{AC,in}$ (W) | 1312.72 | 1330.56 |
| $P_{DC_link}$ (W) | 1232.54 | 1242.08 |
| $P_{Bus}$ (W) | 1149.82 | 1155.95 |
| $\eta_{AC-DC}$ | 93.89 | 93.35 |
| $\eta_{DC-DC}$ | 93.29 | 93.07 |
| $\eta_{overall}$ | 87.59 | 86.88 |

For the constant load condition, the measured PFC isolated DC-DC and the overall efficiencies are 93.89%, 93.29% and 87.59% respectively. Under the representative AI load profile, the corresponding efficiencies decrease to 93.35% and 93.07% respectively, resulting in an overall conversion efficiency of 86.88%. Thus, an overall efficiency reduction of approximately 0.71 percentage points is observed despite maintaining approximately the same average output demand.

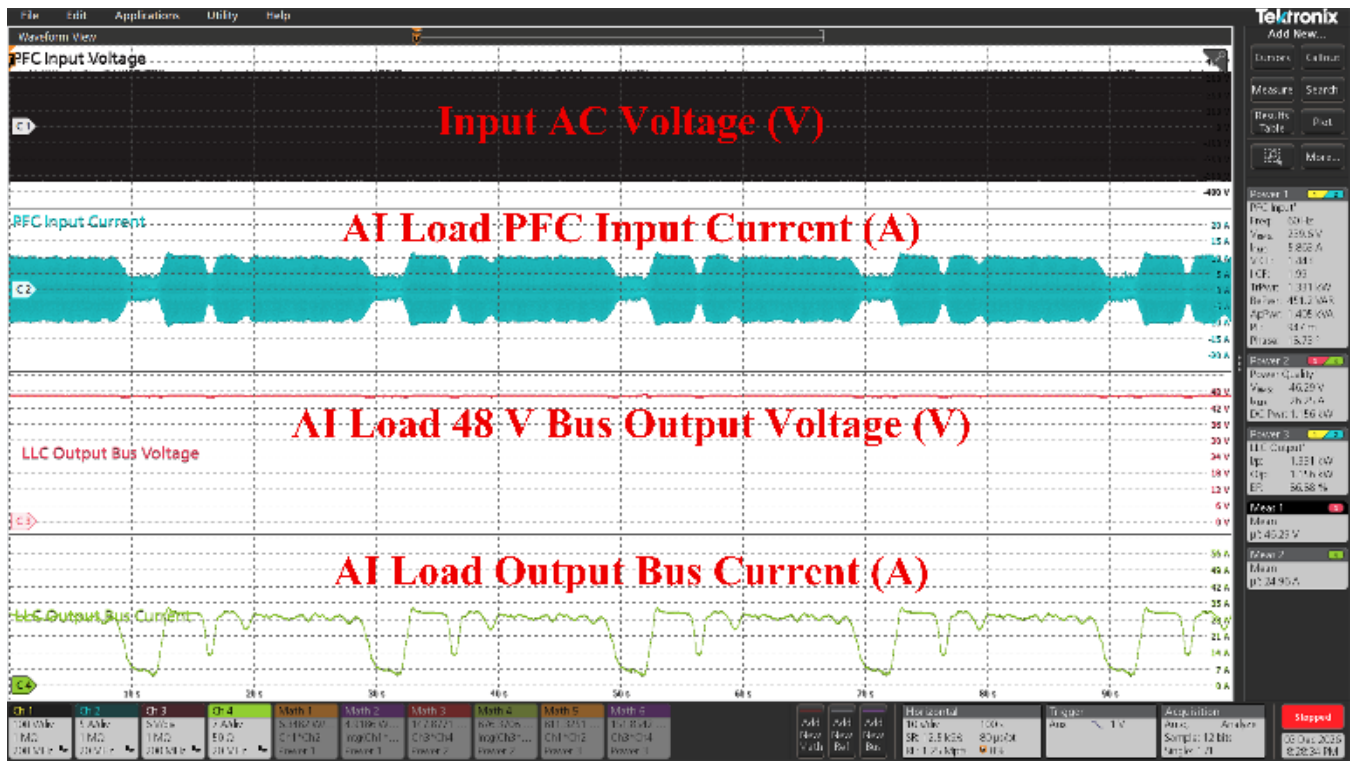

*Fig 7 Experimental results for low frequency fluctuating AI Load (a) PFC input AC voltage, (b) PFC input AC current, (c) LLC output voltage at 48 V bus, (d) LLC output current at 48 V bus*

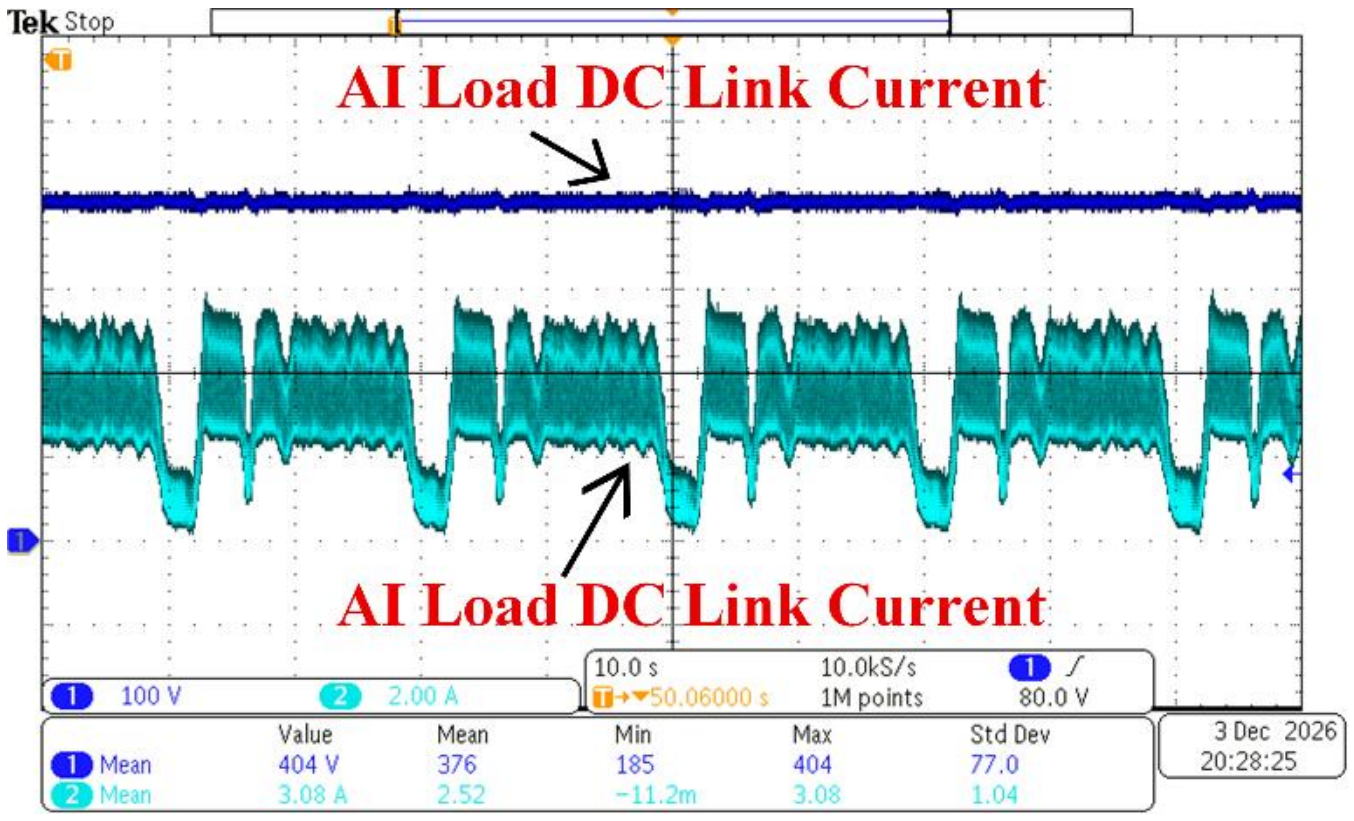

*Fig 8 Experimental results for low frequency fluctuating AI Load (a)400 V DC link voltage, (b) 400 V DC link current*

The measured total conversion losses increase from 162.90 W under constant load operation to 174.62 W under the fluctuating AI load, corresponding to an increase of approximately 7.19 %.

The increase in RMS current under fluctuating load conditions is consistent with an increase in current dependent conduction losses. Furthermore, as discussed in Section II, the converters repeatedly operate at different points along their respective static efficiency characteristics. Consequently, the observed efficiency reduction may include both operating points dependent and additional dynamic loss contributions.

Since several load characteristics vary simultaneously within the representative AI load profile, the controlled square wave experiments presented in the following subsections are employed to investigate the influence of load current excursion, duty ratio, and fluctuation frequency. The measured efficiencies are subsequently compared with the analytical predictions developed in Section II-C to distinguish operating point dependent efficiency variation from additional dynamic effects.

### *B. Influence of Duty Ratio and Load Current Excursion*

To investigate the influence of operating point variation independently of changes in average load demand, controlled two level square wave load profiles are applied to the experimental platform while maintaining an average output current of approximately 25 A. The load fluctuation frequency is maintained at 1 Hz , while the duty ratio is varied from 10% to 90%.

Fig. 9 shows the measured voltage and current waveforms at the AC input and the 48 V output bus for the 50% duty ratio condition while Fig. 10 shows the measured waveforms for the 400 V DC Link. The load current fluctuates between approximately 40 A and 10 A.

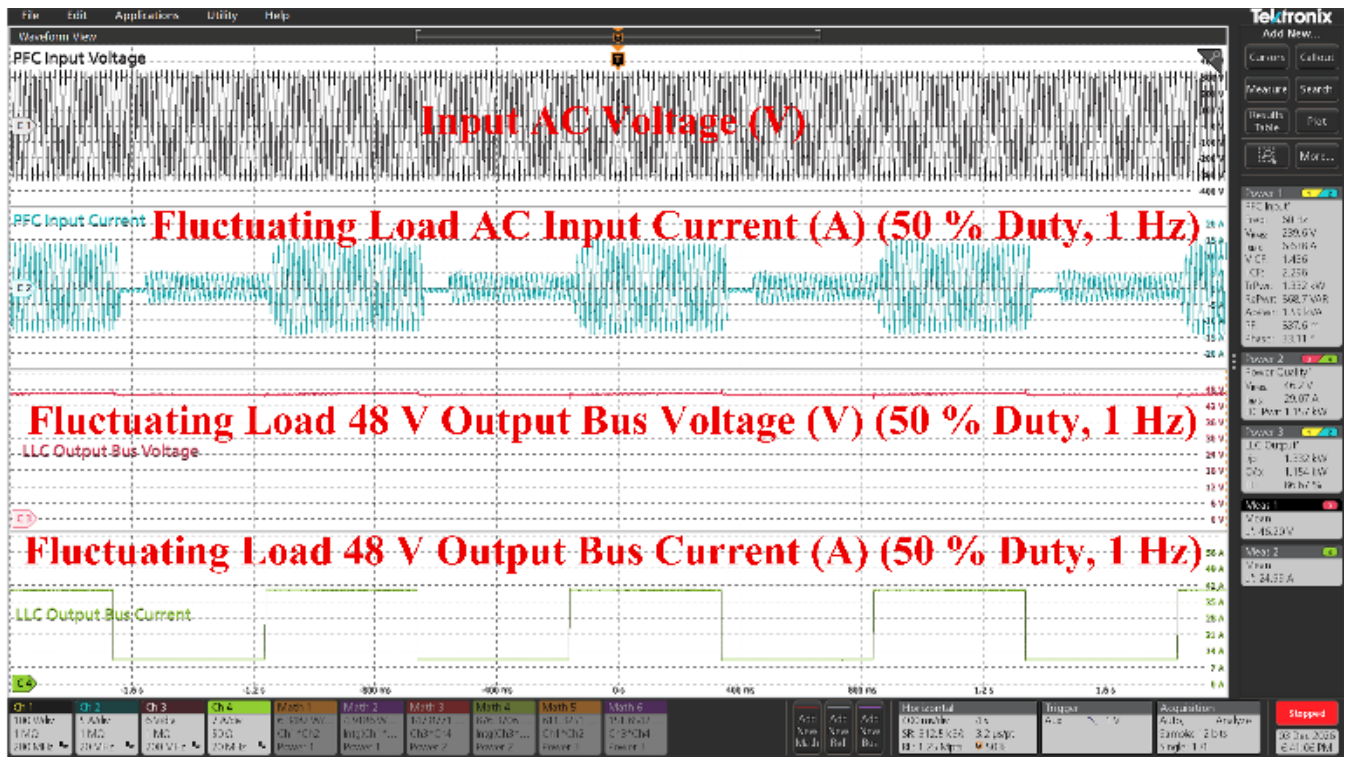

*Fig 9 Experimental results for low frequency square wave load with 50% duty (a) PFC input AC voltage, (b) PFC input AC current, (c) LLC output voltage at 48 V bus, (d) LLC output current at 48 V bus*

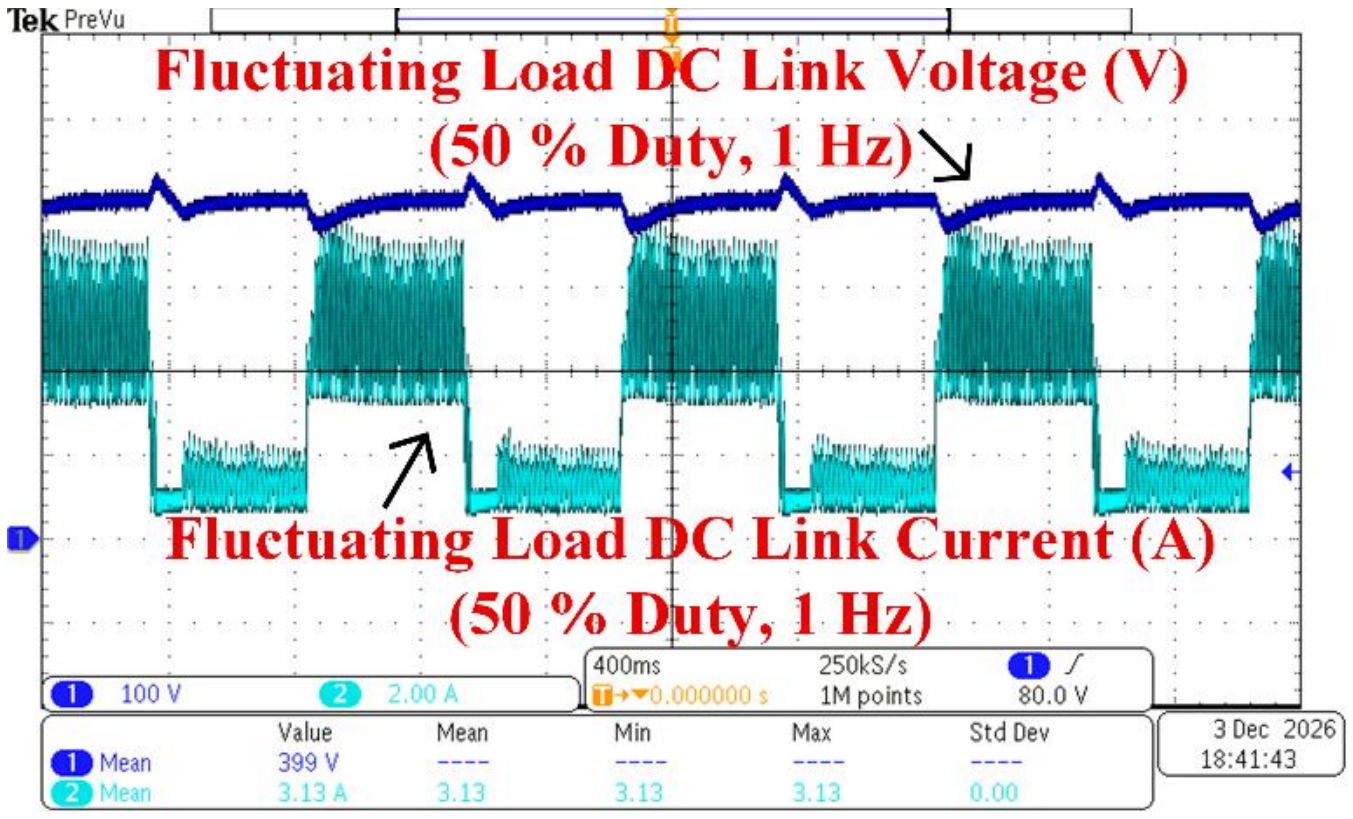

*Fig 10 Experimental results for low frequency square wave load with 50% duty (a)400 V DC link voltage, (b) 400 V DC link current*

Table IV and Table V summarizes the investigated load conditions and the corresponding measured conversion efficiencies. The average output current is maintained constant at 25 A. Although the average load demand remains approximately constant, the current excursion and RMS current vary considerably with the selected high and low current operating points.

The constant load condition produces an overall conversion efficiency of 87.59%, whereas the fluctuating load conditions result in efficiencies ranging from 86.64% to 87.55%. Among the investigated cases, the 50% duty ratio condition produces the largest current excursion of 30 A and lowest overall conversion efficiency of 86.64%, corresponding to an efficiency reduction of 0.95 percentage points.

*Table IV Comparison of operating points for various duty cycle cases for constant average output current*

| Duty (%) | $I_H$ (A) | $I_L$ (A) | $\Delta I$ (A) | $I_{rms}$ (A) |
|---|---|---|---|---|
| 0 | 25 | 25 | 0 | 25 |
| 10 | 40 | 23.33 | 16.67 | 25.56 |
| 30 | 40 | 18.57 | 21.43 | 26.82 |
| 50 | 40 | 10 | 30 | 29.07 |
| 70 | 31.43 | 10 | 21.43 | 26.72 |
| 90 | 26.67 | 10 | 16.67 | 25.35 |

*TABLE V Comparison of converter efficiencies at varying duty cycle cases for constant average output current*

| Duty (%) | $\eta_{AC-DC}$ (%) | $\eta_{DC-DC}$ (%) | $\eta_{overall}$ (%) |
|---|---|---|---|
| 0 | 93.89 | 93.29 | 87.59 |
| 10 | 93.92 | 93.22 | 87.55 |
| 30 | 93.54 | 93.18 | 87.16 |
| 50 | 93.18 | 92.99 | 86.64 |
| 70 | 93.33 | 93.38 | 87.16 |
| 90 | 93.56 | 93.47 | 87.45 |

Fig. 11 shows the measured conversion efficiencies of the PFC, LLC and cascaded conversion system as a function of duty ratio. The dashed horizontal lines represent the corresponding efficiencies under constant load operation.

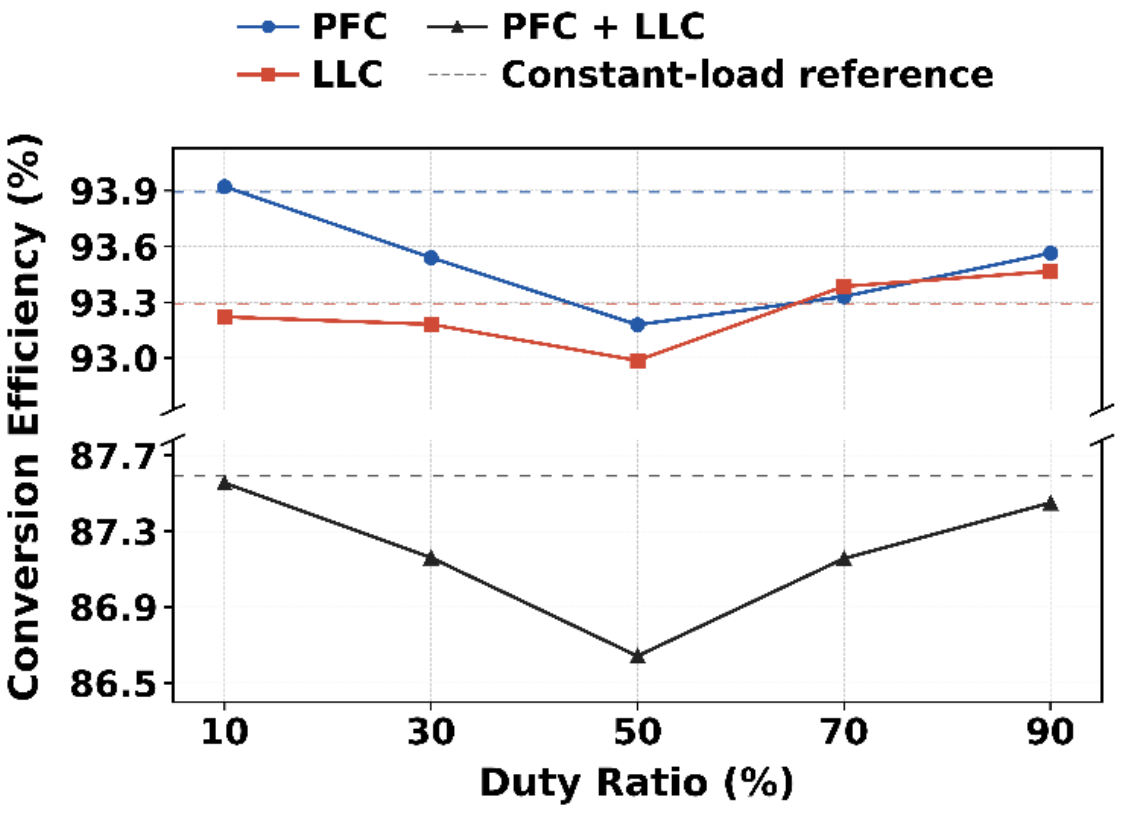

*Figure 11 Experimental Evaluation and Comparison of varying duty cycle with converter efficiency and overall system efficiency*

As observed from Fig. 11, the overall conversion efficiency approaches the constant load efficiency as the current excursion decreases. The 30% and 70 % duty ratio cases, having similar current excursions of approximately 21.43 A, exhibit nearly identical overall conversion efficiencies of 87.16%, despite their different high and low current operating points.

For the 50% duty ratio condition, the RMS output current increases from 24.89 A to 29.07 A, despite maintaining approximately the same average current. The increase in RMS current is consistent with increased current dependent conduction losses. However, the measured efficiency reduction cannot be attributed entirely to the dynamic response of the converters. As discussed in Section II-C, part of this reduction can arise from operation across different regions of the static efficiency characteristics.

## *C. Influence of Load Fluctuation Frequency*

To investigate the influence of load fluctuation frequency independently of other variables, the square wave load shown in Fig. 9 is applied at frequencies of 0.1 Hz, 1 Hz and 2 Hz. The high and low current operating points are maintained at approximately 40 A and 10 A, with a fixed duty ratio of 50 %. Fig. 12 shows the measured voltage and current waveforms at the AC input and the 48 V output bus while Fig. 13 shows the measured waveforms for the 400 V DC link.

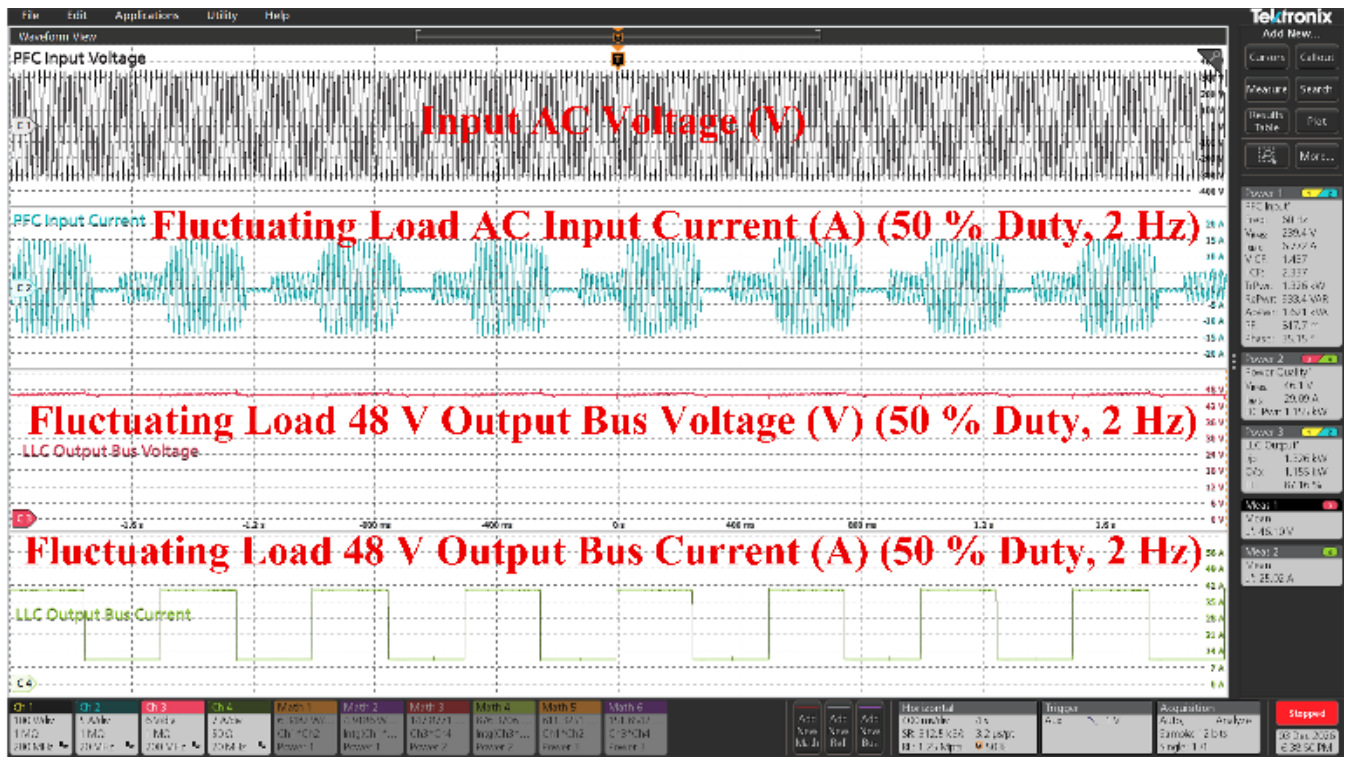

*Fig 12 Experimental results for low frequency square wave load fluctuation at 2Hz (a) PFC input AC voltage, (b) PFC input AC current, (c) LLC output voltage at 48 V bus, (d) LLC output current at 48 V bus*

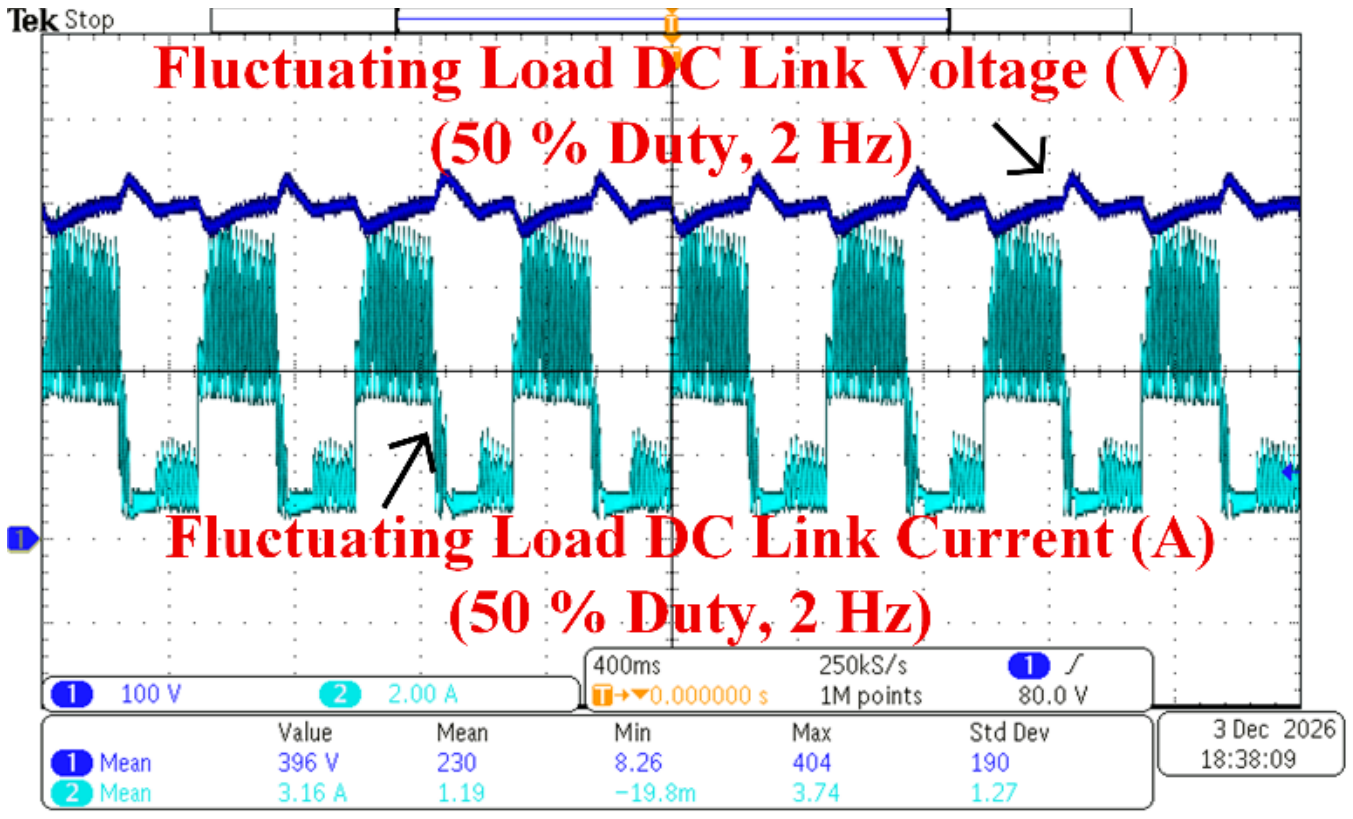

*Fig 13 Experimental results for low frequency square wave load fluctuation at 2Hz (a)400 V DC link voltage, (b) 400 V DC link current*

Table VI summarizes the measured RMS currents at different stages of the power conversion system and their corresponding conversion efficiencies. Although the output RMS current remains nearly constant across the investigated frequencies, the RMS currents at the AC input and 400 V DC link increase with increasing load fluctuations frequency, as shown in Fig. 14.

As the fluctuation frequency increases from 0.1 H to 2Hz, the AC input and DC link RMS currents increase by approximately 3.3% and 2.95 % respectively. Additionally, the input power factor decreases from 0.855 to 0.817. Since the resistive conduction losses are proportional to the square of the RMS current, these increase correspond to approximately 6.74% and 5.99% higher resistive losses in the corresponding current paths, assuming constant resistance.

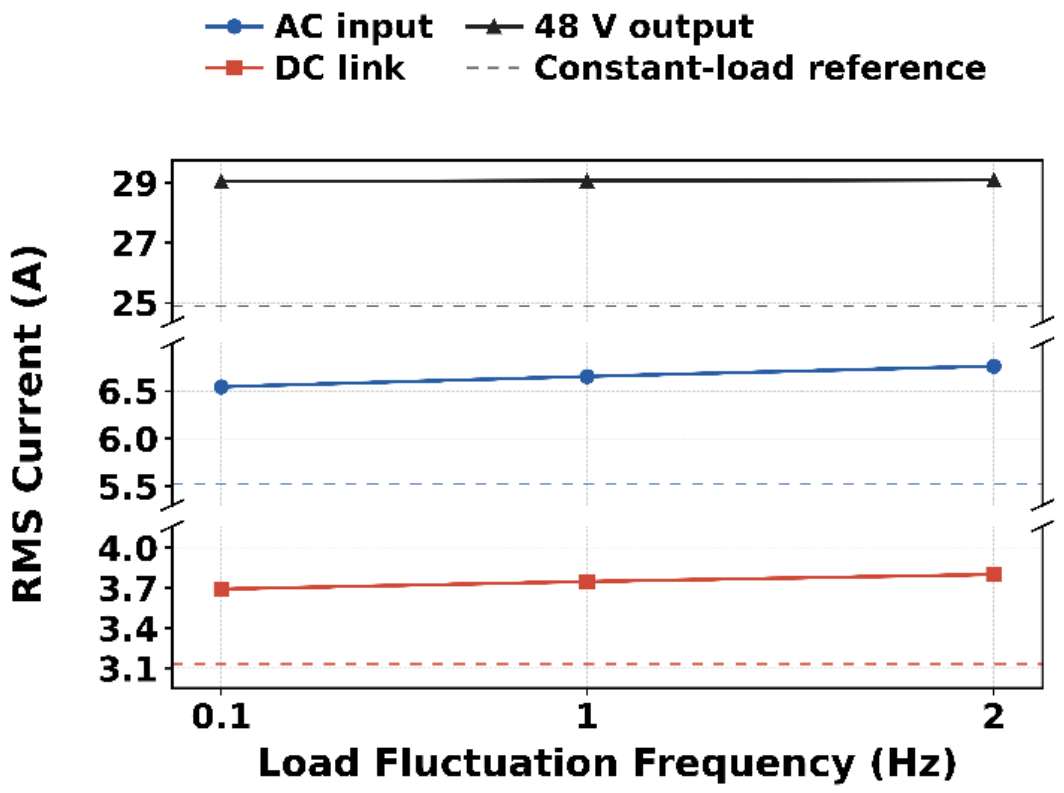

*Fig 14 Comparison of varying load frequency with input and output currents of each converter*

*Table VI Comparison between Constant load at 25A and fluctuating load with variable frequency with average load of 25 A*

| | 0 Hz | 0.1 Hz | 1 Hz | 2 Hz |
| --- | --- | --- | --- | --- |
| $I_{bus,avg}$ (A) | 24.89 | 24.96 | 24.99 | 25.02 |
| $I_{AC,rms}$ (A) | 5.523 | 6.543 | 6.652 | 6.760 |
| $I_{DC\ link,rms\ (A)}$ | 3.133 | 3.691 | 3.747 | 3.800 |
| $I_{bus,rms}$ (A) | 24.89 | 29.04 | 29.07 | 29.09 |
| Power Factor | 0.993 | 0.855 | 0.838 | 0.817 |
| $\eta_{AC-DC}$ (%) | 93.89 | 93.20 | 93.18 | 93.40 |
| $\eta_{DC-DC}$ (%) | 93.29 | 92.78 | 92.99 | 93.51 |
| $\eta_{overall}$ (%) | 87.59 | 86.47 | 86.64 | 87.33 |

Higher RMS currents increase the thermal loading of current carrying components and many necessitate higher component current ratings, larger magnetic components, and additional thermal management to maintain the same design margins. Therefore, from the perspective of upstream current stress and component sizing, lower load fluctuation frequencies are preferable for the investigated operating conditions.

However, the measured overall conversion efficiency increases from 86.47% to 87.33% between 0.1Hz and 2 Hz, while remaining below the constant load efficiency of 87.59%. This indicate that the frequency dependent conversion losses cannot be explained solely by rms current dependent conduction losses, highlighting a tradeoff between conversion efficiency and upstream component current stress.

## V. Conclusion

In this paper analytical and experimental investigation of the influence of fluctuating AI workloads on the efficiency of cascaded power conversion stages has been presented. The proposed energy based cycle average method has been shown to be effective in estimating conversion efficiency of various power conversion stages between the “Grid to GPU” under low frequency fluctuating load cycles. Experimental results demonstrated overall efficiency reductions of 0.71 and 0.95 percentage points under representative AI load and 50% duty ratio operation respectively, despite maintaining approximately the same average load current. Increasing the load fluctuation frequency from 0.1 Hz to 2 Hz, increased the AC input and DC link rms currents by 3.32% and 2.95% respectively, highlighting additional considerations for component sizing and thermal management. The experimental findings excluded the Point of load conversion efficiency down to the chip level, online UPS efficiency and the utility side transformer efficiency. Including these conversion stages will result in further reductions in overall efficiency under low frequency varying load conditions. These will be a subject matter of another paper.

Therefore, in a hyperscale AI datacenter, every swing between the compute and communicate phase costs watts, the datasheet never shows. It is the load that sets the operating points which decides the efficiency of the whole conversion system. When these losses are scaled up to a gigawatt level, losses can amount to an energy loss of a small power plant.

## References

[1] A. Dadashzade, F. Fazel, D. Novosad and M. Tabrizi, "When AI Data Centers Learn, the Lights Flicker: Modeling and Analysis of Active Power Fluctuations in AI Data Centers," in *IEEE/PES Transmission and Distribution Conference and Exposition (T&D)*, Chicago, IL, 2026.

[2] P. Krein, "Data center challenges and their power electronics," *CPSS Transactions on Power Electronics and Applications,* vol. 2, no. 1, pp. 39-46, 2017.

[3] Hewlett Packard Enterprise, "NVIDIA GB200 NVL72 by HPE Data Sheet," 2024. [Online]. Available: https://www.hpe.com/psnow/doc/PSN1014890104BEEN. [Accessed 14 August 2026].

[4] Nvidia, "NVIDIA 800 VDC Architecture," [Online]. Available: https://www.nvidia.com/en-us/data-center/technologies/800-vdc-architecture/. [Accessed 14 August 2026].

[5] A. Pratt, P. Kumar and T. V. Aldridge, "Evaluation of 400V DC distribution in telco and data centers to improve energy efficiency," in *INTELEC 07 - 29th International Telecommunications Energy Conference*, Rome, Italy, 2007.

[6] B. A. Ross and J. Follum, "Electromagnetic Transient Modeling of Large Data Centers for Grid-Level Studies," Pacific Northwest National Laboratory, Richland, WA, 2025.

[7] E. Choukse, et al., "Power Stabilization for AI Training Datacenters," *arXiv:2508.14318v [cs.AR],* 2025.

[8] H. Wang and F. Blaabjerg, "Reliability of Capacitors for DC-Link Applications in Power Electronic Converters - An Overview," *in IEEE Transactions on Industry Applications,* vol. 50, no. 5, pp. 3569 - 3578, 2014.

[9] EdgeTunePower, "ETP AI Load Profile Generator," EdgeTunePower, [Online]. Available: https://www.edgetunepower.com/copy-of-data-center-and-ibr-assessment. [Accessed 16 Nov 2026].

[10] José A Cobos, "High-Current Power Delivery for AI Accelerators: The Case for Direct Power Conversion," in *Energy Conversion Congress & Expo (ECCE) Europe*, Valencia, Spain, 2026.

[11] V. Vorpérian, "Simple Efficiency Formula for Regulated DC-to-DC Converters," *IEEE Transactions on Aerospace and Electronic Systems,* vol. 46, no. 4, pp. 2123-2131, 2010.

[12] M. S. Ko and H. Zhu, "Wide-Area Power System Oscillations From Large-Scale AI Workloads," *IEEE Transactions on Power Systems,* vol. 41, no. 5, pp. 3908-3921, 2026.